\documentclass[10pt,conference]{IEEEtran}
\IEEEoverridecommandlockouts
\usepackage[T1]{fontenc}
\input{glyphtounicode}\pdfgentounicode=1
\usepackage{cite}
\usepackage{amsmath,amssymb,amsfonts}
\usepackage{graphicx}
\usepackage{textcomp}
\usepackage{xcolor}
\usepackage{listings}
\usepackage{booktabs}
\usepackage{tikz}
\usetikzlibrary{arrows.meta,positioning,calc,fit,backgrounds}
\definecolor{fband}{HTML}{F1F3F6}
\definecolor{faccent}{HTML}{2E6DB4}
\definecolor{faccentlt}{HTML}{E8F0FA}
\definecolor{fline}{HTML}{9AA7B6}
\definecolor{fflow}{HTML}{5B6878}
\definecolor{fsub}{HTML}{3C4754}
\usepackage{array}
\usepackage[hidelinks]{hyperref}
\AtBeginDocument{}

\definecolor{codebg}{gray}{0.95}
\definecolor{codekw}{RGB}{0,0,140}
\definecolor{codestr}{RGB}{140,30,30}
\definecolor{codecmt}{gray}{0.40}
\lstdefinelanguage{rego}{morekeywords={package,import,default,if,not,some,every,in,contains,else,with,as,true,false},
  sensitive=true, morecomment=[l]{\#}, morestring=[b]"}
\lstdefinelanguage{json}{morekeywords={true,false,null}, morestring=[b]"}
\begin{document}

\title{A Policy-as-Code Framework for CRA and NIS2 Compliance Tracking: Design and Early Deployment in a National Public-Sector Pilot}

\author{%
\IEEEauthorblockN{Florentina-Mihaela Curc\u{a}\IEEEauthorrefmark{1},
Alexandra Mihaela Chirlejan\IEEEauthorrefmark{1},
Cristina Burc\u{a}\IEEEauthorrefmark{1},\\
Nikolaos Kekatos\IEEEauthorrefmark{2} and
Dragos L\u{a}craru\IEEEauthorrefmark{1}}
\IEEEauthorblockA{\IEEEauthorrefmark{1}The Romanian National Cybersecurity Directorate (DNSC), Bucharest, Romania\\
\{mihaela.curca, alexandra.chirlejan, cristina.burca, dragos.lacraru\}@dnsc.ro}
\IEEEauthorblockA{\IEEEauthorrefmark{2}Clone Systems, Larnaca, Cyprus\\
nkekatos@clone-systems.com}}

\maketitle
{\renewcommand{\thefootnote}{}\footnotetext{\copyright~2026 IEEE. Personal use of this material is permitted. Permission from IEEE must be obtained for all other uses, in any current or future media, including reprinting/republishing this material for advertising or promotional purposes, creating new collective works, for resale or redistribution to servers or lists, or reuse of any copyrighted component of this work in other works. This work has been accepted for publication at the Cyber Research Conference Ireland (CRCI 2026).}}

\begin{abstract}
The Cyber Resilience Act (CRA) and the NIS2 Directive impose overlapping obligations on product manufacturers and on essential and important entities, including public administrations, across the European Union. National transposition laws further change scope, deadlines and evidence requirements. Generic governance, risk and compliance tools do not model legal text as atomic, machine-checkable obligations, and they do not link EU-level provisions to their national transpositions. This paper presents the design of a compliance-tracking framework developed in the CYBER-BRIDGE project. The framework combines a requirements catalogue based on the NIST Open Security Controls Assessment Language, a policy engine built on Open Policy Agent, a national transposition layer and a governance workflow for evidence validation. The catalogue decomposes the CRA and NIS2 into atomic requirements and maps them to ISO/IEC 27001 controls where possible. The policy engine checks evidence automatically where it can and routes the remaining judgements to human reviewers. The framework is being deployed in a public-sector pilot hosted by Romania's National Cybersecurity Directorate. We report early findings from building the catalogue, including open scope questions on CRA product classification and the pressure created by the CRA Article~14 reporting obligations. The paper describes a design and its early deployment; quantitative pilot results are not yet available. We conclude with lessons for other national cybersecurity authorities that build similar tooling.
\end{abstract}


\section{Introduction}
The European Union's Cyber Resilience Act (Regulation (EU) 2024/2847)~\cite{cra} and the NIS2 Directive (Directive (EU) 2022/2555)~\cite{nis2} set binding and auditable cybersecurity obligations. A national cybersecurity authority is affected in two ways. It must demonstrate its own compliance as an essential entity, and it must build or supervise the tools that other entities under its remit use to demonstrate theirs~\cite{curcapolicy}. National transposition adds further requirements. In Romania, NIS2 is given effect through Government Emergency Ordinance (OUG) 155/2024~\cite{oug155} and Law 124/2025~\cite{law124}, which refine its scope, deadlines and reporting channels.

Tracking compliance with these instruments needs more than general-purpose tools. The CRA and NIS2 overlap for entities that both use and supply digital products, and the same evidence often serves several obligations~\cite{eckhardt}. Governance, risk and compliance tools usually store obligations as free-text controls. They do not link an EU-level provision to its national transposition or record whether its evidence can be checked automatically. Recent work encodes CRA obligations as machine-readable policies for manufacturers and open-source projects~\cite{fuchs,sacre}. A national authority has different needs, because it must track both its own compliance and the transposed obligations of the entities it supervises. The technical detail of many CRA obligations is also still open. The Commission has asked CEN, CENELEC and ETSI to develop the harmonised standards that will give products a presumption of conformity~\cite{stdreq}, and these standards are still being drafted. The evidence expected for many requirements will therefore change while a catalogue is in use.

This paper reports on work in CYBER-BRIDGE~\cite{cyberbridge}, a Digital Europe Programme project in which the Romanian National Cybersecurity Directorate (DNSC) develops compliance-tracking tools for the CRA and NIS2. Our approach treats each regulatory obligation as an atomic, machine-checkable requirement. The requirements are stored in a structured catalogue and evaluated by a policy engine against submitted evidence. We call this catalogue the Requirements Register. Each entry records one obligation, its legal source, the evidence that demonstrates it, and whether a machine or a human reviewer can check that evidence (Section~\ref{sec:register}).

The contributions of this paper are (1) a requirements catalogue based on the NIST Open Security Controls Assessment Language (OSCAL)~\cite{oscal}, which decomposes CRA and NIS2 text into atomic requirements and maps them to ISO/IEC 27001 controls~\cite{iso27001}; (2) a policy-as-code encoding of these requirements in Open Policy Agent (OPA)~\cite{opadocs} and its Rego language, with a governance workflow that separates automated checks from decisions that need human sign-off; and (3) early findings from instantiating the framework in a public-sector pilot (UC-03), including open scope questions on CRA product classification and the pressure of CRA Article~14 reporting. UC-03 exercises incident-handling and evidence workflows between public institutions in simulated scenarios, and the policy engine is designed to re-check evidence whenever it changes.

Section~\ref{sec:background} reviews the regulatory context and related work. Section~\ref{sec:design} presents the design of the framework, and Section~\ref{sec:example} follows one requirement from legal text to policy. Section~\ref{sec:pilot} describes the UC-03 pilot. Section~\ref{sec:discussion} discusses open challenges and limitations, Section~\ref{sec:lessons} gives practical lessons for national authorities, and Section~\ref{sec:concl} concludes.

\section{Background and Related Work}\label{sec:background}
The framework builds on the CRA and NIS2, on the OSCAL catalogue standard and on the OPA policy engine. Section~\ref{sec:related} reviews prior work on automating compliance with the two regulations.

\subsection{Regulatory Context}\label{sec:regctx}
NIS2 replaces the earlier distinction between operators of essential services and digital service providers with two categories, essential entities and important entities~\cite{chalubinska}. The category depends mainly on sector criticality and organisational size. Annex~I lists the high-criticality sectors, namely energy, transport, banking, financial market infrastructure, health, drinking water, wastewater, digital infrastructure, ICT service management, public administration and space. Annex~II lists the other critical sectors, namely postal and courier services, waste management, chemicals, food, manufacturing, digital providers and research. Large organisations in Annex~I sectors are generally essential entities, and important-entity status applies more broadly, subject to further size and criticality conditions~\cite{chalubinska,enisa}. Essential entities are supervised ex ante and ex post. Important entities are supervised only ex post, when there is evidence or indication of non-compliance~\cite{nis2}. The applicability field of the Requirements Register records this distinction, because it changes both which obligations apply and how actively an authority assesses them. Article~23 of NIS2 sets three reporting stages for a significant incident. An early warning is due within 24 hours, a full notification within 72 hours, and a final report within one month of the notification.

The CRA applies to products. Manufacturers of products with digital elements must meet baseline requirements for security by design and vulnerability handling for every product in scope. Products classified as important (Annex~III, Classes~I and~II) or critical (Annex~IV) follow stricter conformity assessment procedures under Article~32, and critical products may be required to hold a European cybersecurity certificate under Article~8(1)~\cite{cra}. Classification depends on the core function of a product~\cite{implreg}. Article~7(1) of the CRA provides that integrating an important product does not in itself subject the host product to the stricter procedures~\cite{cra}. Article~14 requires manufacturers to report actively exploited vulnerabilities and severe incidents within fixed deadlines, which also changes how vulnerabilities are coordinated between manufacturers and national computer security incident response teams (CSIRTs)~\cite{ruohonen}. It has applied since 11 September 2026, while most of the Regulation applies from 11 December 2027. Both instruments leave member states discretion over supervisory structures, and NIS2 also leaves wide latitude in transposition. An EU-level compliance catalogue alone is not enough for operational use.

\subsection{Machine-Readable Control Catalogues}\label{sec:oscal}
OSCAL, developed by NIST, defines a family of machine-readable models~\cite{oscal}. A catalog holds the source controls, such as NIST SP 800-53 or, in our case, controls derived from the CRA and NIS2. A profile selects and tailors a baseline from a catalog for a specific use. A component definition describes how a system component satisfies controls and can be reused across implementations. A system security plan documents how a given system implements its controls. Assessment plans and assessment results record what was assessed, how, and with what findings. A plan of action and milestones tracks the remediation of gaps. OSCAL was designed around NIST SP 800-53, but its layers do not depend on the source catalogue. In our framework, the Requirements Register (Section~\ref{sec:register}) occupies the catalog layer. The national transposition mapping occupies the profile layer, and the pilot evidence occupies the component-definition and system-security-plan layers.

OSCAL is also being adopted outside the project. In the United States, FedRAMP's RFC-0024 proposed machine-readable authorization packages for Rev5 cloud authorizations~\cite{fedrampRFC}. After public comment, FedRAMP narrowed the requirement to a semi-structured machine-readable package, which certified cloud services adopt in assessments completed after 1 January 2027~\cite{fedrampNTC}. In Europe, the European Cyber Security Organisation held a session in 2025 on automating audits and cybersecurity compliance with OSCAL, aimed at European practitioners~\cite{ecso}. These developments support the choice of OSCAL in Section~\ref{sec:design}. To our knowledge, no existing tool applies OSCAL to a joint CRA/NIS2 catalogue with a national transposition layer.

\subsection{Policy-as-Code}\label{sec:pac}
Open Policy Agent is a general-purpose policy engine. It evaluates structured input data against policies written in Rego and returns a decision without performing any action itself. OPA, co-founded by engineers at Styra, joined the Cloud Native Computing Foundation in 2018 and reached graduation, the foundation's highest maturity level, in February 2021~\cite{cncf}. At that time it was in production use at organisations including Goldman Sachs, Netflix, Pinterest and T-Mobile. A survey of more than 150 organisations found that 91\% used OPA at some stage from testing to production. The two most common use cases were configuration authorisation, notably Kubernetes admission control through the Gatekeeper sub-project, and authorisation of application interface calls~\cite{cncf}. We adopt OPA instead of a custom rules engine because its language, tools and operating practices are mature. This lets the work focus on encoding CRA and NIS2 obligations.

OPA is mostly used to evaluate machine-readable configuration state, as in Kubernetes admission control. Its use for obligations derived from legal text is less established. Such obligations often need documentary or attestation-based evidence, such as a signed procedure, a completed risk assessment or a notification sent within a deadline. The governance workflow in Section~\ref{sec:gov} addresses this case. OPA checks the structural properties of an evidence artifact, namely its type, presence, recency and signer. A human reviewer judges whether the evidence is adequate.

\subsection{Related Automation Efforts}\label{sec:related}
Several recent works automate compliance with these two instruments. Fuchs~\cite{fuchs}, in a thesis carried out with Fraunhofer AISEC, groups CRA requirements into categories such as resilience fundamentals, incident monitoring, user control and documentation. The thesis demonstrates a proof of concept that automatically verifies one sample CRA obligation. It integrates the Greenbone Vulnerability Manager, an open-source network vulnerability scanner, with Clouditor, an open-source tool from Fraunhofer AISEC for continuous cloud certification that evaluates collected evidence against control requirements. Fuchs finds that requirements on vulnerability prevention and monitoring are the easiest to automate, which agrees with our split between automatable and evidence-reviewed requirements. Opirskyy et al.~\cite{opirskyy} propose an agent-driven Security-as-Code method for NIS2, in which large language models generate OPA/Rego policies from NIS2 text. They demonstrate it on the Article~21 risk-management measures in an AWS/Terraform DevSecOps pipeline. Their approach targets technical infrastructure controls. Our evidence-reviewed and attestation-only check types also cover the documentary and organisational evidence that a public administration must produce. The OSCAL ecosystem includes the Compliance-to-Policy project, which compiles OSCAL controls into policies for engines such as OPA and Kyverno~\cite{sailer}. Our framework uses the same OSCAL and OPA pairing for EU control baselines. Sacr\'e et al.~\cite{sacre} encode CRA requirements as machine-readable policies to assess open-source projects, and Iyenghar~\cite{iyenghar} derives the evidence that a manufacturer's vulnerability-handling process must produce under the CRA. For the CRA, CYBERFORT~\cite{cyberfort} links each product risk through controls, policies and evidence to the CRA obligations it satisfies, for small and medium-sized enterprises that place products on the market. A practitioner case study applies CYBERFORT to an AI-augmented security monitoring product, including readiness for Article~14 reporting~\cite{crasiem}. Both works target manufacturers. Our work targets a supervisory authority.

In these works and in ours, automation is more mature for technical obligations such as vulnerability scanning, configuration hardening and access control. It is less mature for organisational and documentary obligations such as the adequacy of risk assessments, staff-training records and notification workflows between institutions. These obligations form a larger part of the compliance burden of a public administration than of a cloud-native product vendor. None of the approaches above has been evaluated in a public-sector setting that spans several institutions, as UC-03 does. Sections~\ref{sec:example} and~\ref{sec:pilot} address this setting.

\subsection{Positioning}
Our framework covers two EU instruments that apply at the same time, a national transposition layer below them, and a policy engine that handles both machine-checkable and evidence-based obligations in one catalogue. The works in~\cite{fuchs} and~\cite{opirskyy} automate the technical controls of a single regulation. The Compliance-to-Policy project~\cite{sailer} provides a general compilation mechanism without an EU catalogue or a transposition layer.

The works in~\cite{fuchs} and~\cite{opirskyy} also assume one organisation that controls its own infrastructure, such as a manufacturer that assesses its product or a cloud tenant that runs its own pipeline. UC-03 (Section~\ref{sec:pilot}) spans several institutions. Under NIS2 Articles~15 and~23, information from several independent public bodies with no shared infrastructure must be shared and coordinated. The governance workflow (Section~\ref{sec:gov}) must therefore support evidence reconciliation across entities, escalation delays and disputed classifications. A single-tenant DevSecOps pipeline does not provide these functions.

\section{System Design}\label{sec:design}
\begin{figure}[t]
\centering
\begin{tikzpicture}[
  font=\rmfamily\footnotesize,
  box/.style={draw=fline, line width=0.6pt, fill=white, rounded corners=2pt, align=center, inner xsep=3pt, inner ysep=5pt, minimum height=14mm, text width=2.85cm},
  core/.style={draw=faccent, line width=1.1pt, fill=faccentlt, rounded corners=2pt, align=center, inner xsep=3pt, inner ysep=5pt},
  arr/.style={-{Stealth[length=4pt,width=3.5pt]}, line width=0.8pt, fflow},
  arrb/.style={-{Stealth[length=4pt,width=3.5pt]}, line width=0.9pt, faccent},
  lab/.style={font=\scriptsize, inner sep=1.5pt, text=fsub},
  tag/.style={font=\scriptsize\itshape, fill=white, draw=fline, line width=0.4pt, rounded corners=1.5pt, inner sep=1.2pt, text=fsub},
  band/.style={fill=fband, rounded corners=3pt, inner xsep=4pt, inner ysep=3pt},
  bandlab/.style={font=\scriptsize, text=fsub, rotate=90, anchor=south, align=center, inner sep=1pt},
]
\node[box] (eu) at (0,0) {\textbf{EU legal text}\\CRA 2024/2847,\\NIS2 2022/2555};
\node[box] (nat) at (3.7,0) {\textbf{Transposition}\\OUG 155/2024,\\Law 124/2025};
\node[core, text width=6.55cm, minimum height=10.5mm] (reg) at (1.85,-1.85) {\textbf{Requirements Register}\\[1pt]
  OSCAL-style catalogue, ISO/IEC 27001 mapping\\[1pt]
  {\scriptsize check type; status draft $\rightarrow$ validated $\rightarrow$ approved}};
\node[core, text width=2.85cm, minimum height=14mm] (pe) at (0,-3.8) {\textbf{Policy engine}\\OPA / Rego};
\node[box] (ev) at (3.7,-3.8) {\textbf{Evidence}\\reports, plans, logs};
\node[box] (ok) at (0,-5.95) {\textbf{Compliant}\\automatable checks};
\node[box] (rv) at (3.7,-5.95) {\textbf{Human reviewer}\\governance workflow};
\begin{scope}[on background layer]
  \node[band, fit=(eu)(nat)(reg)] (b1) {};
  \node[band, fit=(pe)(ev)] (b2) {};
  \node[band, fit=(ok)(rv)] (b3) {};
\end{scope}
\node[bandlab] at (b1.west) {\textbf{Catalogue}\\III-A, III-B};
\node[bandlab] at (b2.west) {\textbf{Checking}\\III-C};
\node[bandlab] at (b3.west) {\textbf{Review}\\III-D};
\foreach \n/\t in {nat/DNSC, reg/DNSC, pe/automated, ev/institutions, ok/automated, rv/DNSC}
  \node[tag, anchor=center] at ($(\n.north east)+(-0.42,0)$) {\t};
\draw[arr] (eu.south) -- node[lab, right] {decompose} (eu.south |- reg.north);
\draw[arr] (nat.south) -- node[lab, right] {map} (nat.south |- reg.north);
\draw[arrb] (pe.north |- reg.south) -- node[lab, right] {Rego policies} (pe.north);
\draw[arr] (ev.west) -- (pe.east);
\draw[arrb] ([xshift=-0.7cm]pe.south) -- node[lab, left] {pass} ([xshift=-0.7cm]ok.north);
\draw[arr] ([xshift=0.7cm]pe.south) |- node[lab, pos=0.75, above] {needs review} ($(rv.north)+(0,0.33)$) -- (rv.north);
\draw[arr, dashed] (rv.east) -- ++(0.32,0) |- node[lab, pos=0.25, fill=white, rotate=90] {open items} (reg.east);
\end{tikzpicture}
\caption{Overview of the framework, with the section that describes each part. Tags show who acts. Blue arrows mark the automated path. Entries the policy engine cannot decide go to a DNSC reviewer, and open items return to the catalogue.}
\label{fig:overview}
\end{figure}
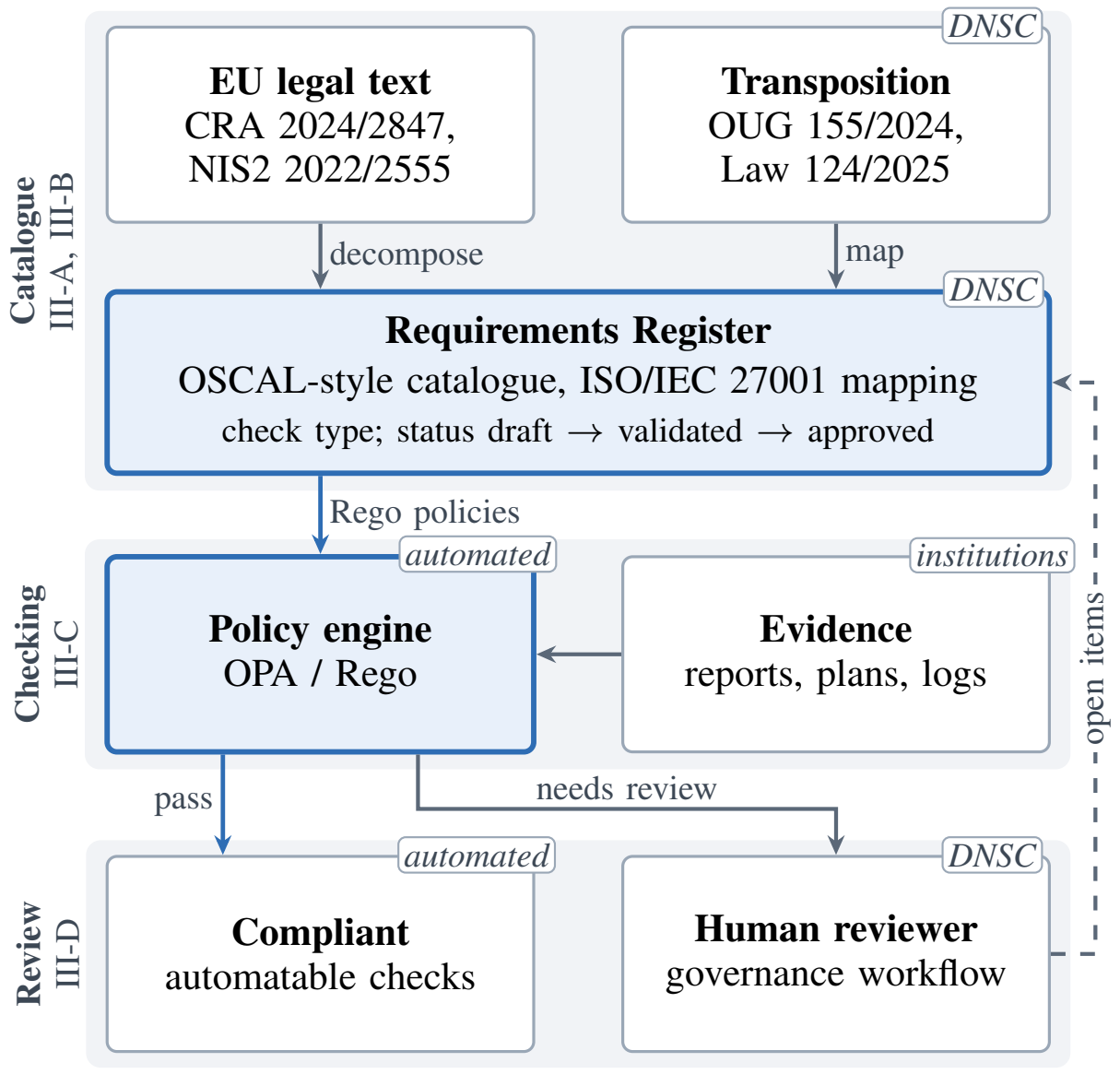

The framework has four parts: a catalogue of requirements, a national transposition layer, a policy engine and a governance workflow. Fig.~\ref{fig:overview} shows how they connect.

\subsection{Requirements Register}\label{sec:register}
The Requirements Register is the central catalogue of the framework. Each row is an atomic requirement decomposed from the CRA or NIS2, that is, a single obligation that can be judged compliant or non-compliant on its own. The DNSC compliance team decomposed the requirements from the consolidated texts of the CRA and NIS2, article by article. A language model assisted this analysis by proposing candidate splits, and the team accepted, merged or rewrote each one manually. An entry was split until it named one obligated party, one action and one verifiable condition. For example, the reporting stages of NIS2 Article~23(4) became separate entries, one per report. A second team member then reviewed each entry against the legal text and its applicability condition. Disagreements were recorded as open governance items (Section~\ref{sec:gov}). At the time of writing the Register holds 130 requirements. Each requirement has a stable identifier, the source instrument and article, an obligation type (e.g., risk assessment, notification, technical control, documentation), an applicability condition (entity category, product risk class), an evidence type, an artifact type for the expected document or system export, a check type (automatable, evidence-reviewed or attestation-only) and a validation status (draft, validated or approved). When a requirement corresponds to an ISO/IEC 27001 control, the Register records the mapping, so that certified organisations can reuse their existing evidence. Such reuse needs a review step, because a weak answer or attestation that propagates through a cross-framework mapping counts as evidence for every obligation it maps to~\cite{amplifier}.

Table~\ref{tab:schema} lists the schema fields with illustrative values, and Section~\ref{sec:example} follows one requirement from legal text to policy.

\begin{table}[t]
\caption{Requirements Register schema (illustrative values)}\label{tab:schema}
\centering\footnotesize\setlength{\tabcolsep}{4pt}
\begin{tabular}{@{}lll@{}}
\toprule
\textbf{Field} & \textbf{Meaning} & \textbf{Example}\\
\midrule
requirement\_id & Catalogue identifier & CB-N2-021b\\
source & Instrument, article & NIS2, Art.~21(2)(b)\\
obligation\_type & Obligation category & incident-handling\\
applicability & Scope condition & Annex~I entity\\
evidence\_type & Proof expected & tested response plan\\
artifact\_type & Supporting artifact & incident response plan\\
check\_type & auto / evid.-reviewed / attest.-only & evid.-reviewed\\
iso27001\_map & ISO/IEC 27001 crosswalk & A.5.26\\
status & draft / valid. / approved & draft\\
\bottomrule
\end{tabular}
\end{table}

Most of the 130 requirements are still in draft status, because the early phase of the work gave priority to coverage over validation. Section~\ref{sec:discussion} discusses the schema and scope gaps found so far.

\subsection{National Transposition Layer}\label{sec:transp}
NIS2 leaves transposition choices to member states. An EU-level catalogue cannot say which deadline applies to a Romanian entity or which national authority receives a notification. The framework adds a transposition layer for this purpose. It is a mapping table that links each EU-level requirement to the corresponding provisions of OUG 155/2024 and Law 124/2025, and it records where national law narrows, widens or re-times the obligation. The mapping is kept outside the base catalogue, so the catalogue is not copied for each member state. Other national authorities can reuse the EU-level requirements, which supports the cross-border dissemination goals of CYBER-BRIDGE.

\subsection{Policy Engine}
Requirements with the automatable check type are compiled into Rego policies. These policies evaluate structured evidence, such as configuration exports, log excerpts or structured attestations, against the condition taken from the legal text. Evidence-reviewed and attestation-only requirements also pass through the engine. For these requirements, OPA checks that the required artifact is present, has the correct type and has not expired. A human reviewer judges its adequacy through the governance workflow. The same split between automated checks and human approval is used for AI-proposed remediation actions in security operations~\cite{nemo}. This separation makes clear which decisions the engine takes, which matters for a tool whose outputs may support regulatory reporting.

\subsection{Governance Workflow}\label{sec:gov}
Each requirement moves through three states, draft, validated and approved. A draft entry awaits legal and technical review. A validated entry has been checked for schema completeness and correct national mapping. An approved entry has been signed off by the designated compliance owner and can be used in reporting. Some scope questions cannot be resolved by the catalogue authors alone, for example whether a component falls under CRA Annex~III (important products) or Annex~IV (critical products), and which Annex~VIII conformity assessment procedure then applies. These questions are recorded as open governance items attached to the affected requirements. The completeness of the catalogue can be assessed at any time.

\section{Worked Example}\label{sec:example}
This section follows one requirement from legal text to policy. The identifiers, field values and code are illustrative. They show the encoding approach and are not an export from the Register, which is still under validation.

\subsection{Legal Text to Atomic Requirement}
NIS2 Article~21(2)(b) requires essential and important entities to include incident handling in their cybersecurity risk-management measures. For digital infrastructure, ICT service management and digital providers, Commission Implementing Regulation (EU) 2024/2690 specifies these measures in detail~\cite{ir2690}, and ENISA's technical guidance gives examples of the evidence that demonstrates them~\cite{enisaguide}. This obligation becomes one atomic requirement, CB-N2-021b, shown in the example row of Table~\ref{tab:schema}. Its obligation type is incident-handling. Its check type is evidence-reviewed, because an incident-handling capability is judged from a tested procedure and its review history, which no single system flag can show. The requirement maps to ISO/IEC 27001 control A.5.26 (response to information security incidents), so a certified entity can submit its existing ISO/IEC 27001 evidence.

\subsection{OSCAL-Style Catalogue Fragment}
The requirement is stored as an OSCAL-style control (Listing~\ref{lst:oscal}). The obligation type, check type and ISO/IEC 27001 mapping are stored as properties, so the policy engine and the governance workflow read the same catalogue entry.

\begin{lstlisting}[language=json, float=t, caption={OSCAL-style catalogue entry for CB-N2-021b (illustrative).}, label={lst:oscal}]
{
  "control": {
    "id": "cb-n2-021b",
    "title": "Incident-handling capability
              (NIS2 Art. 21(2)(b))",
    "props": [
      {"name": "obligation-type",
       "value": "incident-handling"},
      {"name": "check-type",
       "value": "evidence-reviewed"},
      {"name": "iso27001-map", "value": "A.5.26"}
    ]
  }
}
\end{lstlisting}

\subsection{Rego Policy Fragment}
The check type is evidence-reviewed, so the Rego policy in Listing~\ref{lst:rego} does not judge whether the incident-handling procedure is adequate. It checks that the evidence artifact exists, has the correct type, was tested within the last year and carries a reviewer sign-off. If the plan is present but untested or unsigned, the \texttt{needs\_review} rule sends the entry to a human reviewer instead of marking it non-compliant (Section~\ref{sec:gov}). Section~\ref{sec:pilot} describes the pilot in which requirements of this kind, in particular the NIS2 Article~21 and Article~23 requirements, are used.

\begin{lstlisting}[language=rego, float=t, caption={Rego policy for CB-N2-021b (illustrative, OPA~1.x).}, label={lst:rego}]
package cyberbridge.nis2.art21b

default compliant := false

compliant if {
  input.evidence.artifact_type == "incident_response_plan"
  input.evidence.last_tested_days_ago <= 365
  input.evidence.reviewer_signoff == true
}

needs_review if {
  not compliant
  input.evidence.artifact_type == "incident_response_plan"
}
\end{lstlisting}

\section{Public-Sector Pilot: UC-03}\label{sec:pilot}
UC-03 involves four parties. DNSC, established by OUG 104/2021~\cite{oug104}, acts both as the national CSIRT and as the authority that authors the Requirements Register. Institution~A and Institution~B are public bodies within the scope of NIS2. They submit incident reports and supporting evidence to DNSC. A partner CSIRT in another member state receives corrections or indicators of compromise through the CSIRTs network. The scenarios below exercise the reporting and cooperation obligations that the Register encodes.

UC-03 is the public-sector pilot hosted by DNSC within the CYBER-BRIDGE use cases (D2.1~\cite{d21}, \S4.4). It has two scenarios, SC-03-01 and SC-03-02. Both test whether a threat-intelligence-sharing platform can detect, correlate and correct compromised or contradictory information exchanged between public institutions. NIS2 and the CRA both impose cooperation obligations that apply to this exchange.

\subsection{SC-03-01: Coordinated Log Manipulation and Incident Misclassification}
In this scenario, an attacker with limited access, for instance through stolen credentials or a weakly protected administrator account, manipulates log entries, delays event recording or inserts misleading context~\cite{aisoc}. The manipulation causes no visible malfunction. The scenario tests detection by correlation. Two public institutions report partly overlapping events with different severity classifications. The platform must find the discrepancies in timestamps, event order and asset identifiers, and it must rebuild a validated timeline from independent sources such as network observations, authentication logs and external threat intelligence~\cite{rvfabric}. If the wrong information has already been shared with a partner CSIRT, the scenario ends with a cross-border correction. The scenario includes two failure modes by design. A false negative occurs when the manipulation stays below the normal variation and is not detected. A false positive occurs when a legitimate discrepancy is flagged as manipulation.

The parties are Institution~A and Institution~B, each with its own log collection and security monitoring tools, DNSC as national CSIRT, and a partner CSIRT that receives a cross-border notification when a correction is needed. The attacker appears only through the altered log records. The scenario has four steps. (1)~Both institutions log events from the same incident, and the simulated attacker alters the records of Institution~B, for example with a delayed timestamp, an added service account or a lowered severity. (2)~Both institutions submit incident reports as usual, unaware of the discrepancy. (3)~The platform aligns the two reports by asset identifier and time window and flags the divergence, for example a timestamp gap that does not fit the network topology or a severity that contradicts the authentication logs. (4)~DNSC reviews the flagged divergence and rebuilds the timeline from the independent sources. If the wrong version was already sent to a partner CSIRT, DNSC issues a correction through the CSIRTs network established under NIS2 Article~15.

\subsection{SC-03-02: Cross-Border Phishing Campaign and Coordinated Response}
This scenario models a phishing campaign against staff of several Romanian public institutions. The messages imitate trusted institutional communications and lead to fraudulent login pages. The scenario tests aggregation and scope determination. Each institution sees local authentication anomalies, such as unusual locations, unusual hours or repeated failed logins. The campaign becomes visible only when DNSC correlates the reports of several institutions. DNSC then decides whether the campaign is limited to Romania or is part of an EU-wide operation, and this decision determines whether indicators of compromise are shared with a CSIRT in another member state~\cite{sandbox}. The scenario also tests the delay of this decision. Cross-border relevance may be confirmed after national guidance has already been issued. The platform must then support revised guidance without confusing institutions that have already acted.

The parties are the staff who receive the messages, the identity and access management logging of each institution, DNSC in its aggregation role, and a partner CSIRT that may receive or contribute indicators of compromise. The scenario has four steps. (1)~The simulated campaign sends near-identical phishing messages within a short time to staff at several institutions, each from a plausible internal sender and with a link to a credential-harvesting page. (2)~The identity system of each institution logs the resulting anomalies, such as logins from unfamiliar locations, requests outside working hours and clusters of failed attempts. No single institution has enough information to recognise the campaign. (3)~DNSC aggregates the reports, sees the full scope of the campaign and decides whether it is a domestic incident or part of an EU-wide operation that warrants sharing indicators with a partner CSIRT. (4)~If this decision comes after national guidance has been issued, the scenario tests whether revised guidance can be sent without contradicting the earlier guidance.

\subsection{Common Regulatory Framing}
Both scenarios use the same regulatory baseline: NIS2 Article~21 (cybersecurity risk-management measures), Article~23 (incident reporting at 24 hours, 72 hours and one month) and Article~15 (CSIRTs network), CRA Article~14 (reporting obligations of manufacturers), General Data Protection Regulation (GDPR)~\cite{gdpr} Articles 5, 6, 32 and 33, and the national transposition through OUG 155/2024 and Law 124/2025. Both scenarios draw on one subset of the Requirements Register.

\subsection{Use of the Framework in UC-03}
Each scenario step that produces or consumes a regulated report maps to Register entries, as listed in Table~\ref{tab:uc03}. The policy engine checks the structural conditions of each submission (presence, type, deadline). The governance workflow routes disputed classifications and cross-border corrections to a DNSC reviewer.

\begin{table}[t]
\caption{Mapping of UC-03 scenario steps to Register entries (identifiers illustrative)}\label{tab:uc03}
\centering\footnotesize
\begin{tabular}{@{}>{\raggedright\arraybackslash}p{1.9cm}>{\raggedright\arraybackslash}p{2.1cm}>{\raggedright\arraybackslash}p{1.6cm}>{\raggedright\arraybackslash}p{1.3cm}@{}}
\toprule
\textbf{Scenario step} & \textbf{Obligation} & \textbf{Register entry} & \textbf{Check type}\\
\midrule
SC-03-01 (2), SC-03-02 (2): institutions report incidents & NIS2 Art.~23(4)(a)--(b), 24\,h/72\,h & \mbox{CB-N2-023a}\newline\mbox{CB-N2-023b} & automatable\\
SC-03-01 (4): DNSC corrects a forwarded report & NIS2 Art.~23(4)(c)--(d) inputs, Art.~15 & \mbox{CB-N2-023c}\newline\mbox{CB-N2-023d} & evid.-reviewed\\
SC-03-02 (3): DNSC decides on cross-border scope & NIS2 Art.~23(6), Art.~15 & \mbox{CB-N2-023-6} & evid.-reviewed\\
Both: incident-handling capability of each institution & NIS2 Art.~21(2)(b) & \mbox{CB-N2-021b} & evid.-reviewed\\
\bottomrule
\end{tabular}
\end{table}

\subsection{Evaluation Status}
The success thresholds and performance indicators of both scenarios depend on the evaluation framework of the project, which D2.1 was still defining. They depend on the evaluation framework of the project, which was still under development. This paper therefore reports the design and regulatory framing of the scenarios and no quantitative pilot outcomes (Section~\ref{sec:limits}).

Because UC-03 runs inside the authority that authors the catalogue, it tests the framework itself. If DNSC finds an obligation hard to model or evidence for its own operations, the schema, wording or automatability of that requirement is changed before the catalogue is offered to other entities under DNSC supervision.

\section{Discussion: Open Challenges}\label{sec:discussion}
This section reports the open issues raised by catalogue construction, the limitations of the work and the threats to validity.

\subsection{Operational Findings}\label{sec:findings}
Four issues remain open at the time of writing. Some notification requirements have no check\_type value, and at least one requirement has no artifact\_type value. These gaps block automatic policy compilation until they are fixed, and the worked example in Section~\ref{sec:example} therefore uses a fully populated row. The CRA Article~32 conformity assessment routes and the applicability of Annexes III, IV and VIII to specific product categories are not yet decided, and the catalogue records them as open items. The harmonised standards requested for the CRA~\cite{stdreq} are not yet published, so the evidence types of many CRA requirements remain provisional. The ISO/IEC 27001 mapping is incomplete for CRA requirements, which limits the reuse of existing certification evidence. The CRA Article~14 reporting obligations have applied since 11 September 2026, so the requirements that implement them are validated before the rest of the catalogue.

\subsection{Limitations}\label{sec:limits}
This paper reports a design and its early deployment. It does not report a completed evaluation, and three limitations follow. No quantitative pilot results are reported, because the Register is still mostly in draft status and SC-03-01 and SC-03-02 have not completed a full reporting cycle. Metrics such as reviewer workload, time to evidence or the false-positive rate of automated checks would not yet be meaningful. The framework has been applied to one national transposition, Romania's. Whether the transposition layer works for a member state with a different transposition structure is an open question. The same authority authors the catalogue and hosts the pilot, so self-assessment bias is a risk. The evaluation can control for it by including reviewers from outside the catalogue team once the Register is validated.

\subsection{Generalisability to Other Member States and Sectors}
The transposition layer (Section~\ref{sec:transp}) was designed to keep the EU-level catalogue reusable, and this reuse has not yet been tested. Two factors will affect transfer to another member state. Romania transposes NIS2 through one main instrument (OUG 155/2024) and a law that approves and amends it (Law 124/2025). A member state that uses several sector-specific instruments, or that delegates discretion to regional or sector regulators, needs one-to-many mappings in the transposition layer instead of the mostly one-to-one mappings used here. This requires an extension of the schema. In addition, UC-03 runs inside the authority that supervises other entities under NIS2 and the CRA. The framework has not been tested by a regulated entity that uses a catalogue authored elsewhere, which raises separate questions of trust and update propagation. We found no existing EU-specific catalogue of this kind (Section~\ref{sec:oscal}), so the DNSC catalogue could serve as a starting point for cross-border reuse. Reuse by another national authority remains to be tested.

\subsection{Threats to Validity}
We use the validity categories common in empirical software engineering. \emph{Construct validity.} The check-type taxonomy (automatable, evidence-reviewed, attestation-only) is our own. It follows from what OPA can decide without human judgement (Section~\ref{sec:pac}), but another taxonomy could classify the 130 requirements differently, and we have not measured inter-rater agreement on check-type assignment. \emph{Internal validity.} The same team authors the Register and runs the pilot, so an improvement in, for example, evidence completeness could reflect the team steering the pilot towards what the catalogue expects (Section~\ref{sec:limits}). \emph{External validity.} UC-03 is one public-sector pilot in one national authority, and Section~\ref{sec:limits} and the previous subsection discuss transfer to other settings. \emph{Conclusion validity.} This category does not yet apply, because the paper reports no quantitative results. The planned quantitative evaluation should address all four categories from the start.

\section{Practical Implications for National Cybersecurity Authorities}\label{sec:lessons}
The design in Section~\ref{sec:design} and the findings in Section~\ref{sec:findings} give three practical lessons for other national cybersecurity authorities that build similar tools. The lessons do not depend on the technologies used.

\subsection{Separate the Catalogue from the Transposition}
Keeping the national transposition mappings in a separate layer (Section~\ref{sec:transp}) allowed most of the Register to be built before the national legal review was complete. Requirements were written against the EU text while the national mapping progressed in parallel. An authority that starts a similar catalogue should expect the national mapping to lag behind the EU-level catalogue and should plan for it.

\subsection{Build the Governance Workflow Early}
Early in the work, we considered adding the draft, validated and approved workflow (Section~\ref{sec:gov}) after the catalogue was complete. In practice, the workflow made it possible to build an incomplete catalogue safely. Open scope questions (CRA Annexes III, IV and VIII) and schema gaps (Section~\ref{sec:findings}) are recorded as governance items and are not filled with default values. The catalogue grew to 130 requirements without these gaps being counted as validated coverage. An authority that postpones the workflow may later be unable to tell which entries are ready.

\subsection{State the Check Type of Each Requirement}
Automation is mature for technical obligations and limited for organisational and documentary ones (Section~\ref{sec:related}). This follows from what a policy engine can evaluate without human judgement (Section~\ref{sec:pac}). A compliance-tracking rollout should therefore state the check type of each requirement from the start (Table~\ref{tab:schema}). In our catalogue, evidence-reviewed and attestation-only requirements are currently the larger share of the 130 requirements.

\section{Conclusion and Future Work}\label{sec:concl}
This paper presented the design of a policy-as-code framework for tracking CRA and NIS2 compliance. The framework combines an OSCAL-style requirements catalogue, an OPA-based policy engine, a national transposition layer and a governance workflow. We reported early findings from building the catalogue and from its early deployment in a public-sector pilot. Future work will complete the validation of the 130-requirement catalogue and resolve the open questions on the CRA annexes. Once SC-03-01 and SC-03-02 have run for a full reporting cycle, we will evaluate the pilot quantitatively in terms of time to evidence, reviewer workload and the false-positive rate of automated checks. We will also test whether the transposition layer transfers to the NIS2 transposition of a second member state.

\section*{Acknowledgment}
This work has received funding from the European Union's Digital Europe Programme under Grant Agreement No.~101249702 (CYBER-BRIDGE). Views and opinions expressed are those of the author(s) only and do not necessarily reflect those of the European Union or the European Cybersecurity Competence Centre. Neither the European Union nor the granting authority can be held responsible for them.

\IEEEtriggeratref{20}


\begin{thebibliography}{99}
\footnotesize
\bibitem{cra} Regulation (EU) 2024/2847 of the European Parliament and of the Council of 23 October 2024 on horizontal cybersecurity requirements for products with digital elements (Cyber Resilience Act), OJ L, 2024/2847, 20 Nov. 2024.
\bibitem{nis2} Directive (EU) 2022/2555 of the European Parliament and of the Council of 14 December 2022 (NIS2 Directive), OJ L 333, 27 Dec. 2022.
\bibitem{curcapolicy} M. Curc\u{a} and N. Kekatos, ``Cybersecurity policy, strategic resilience and the governance of emerging technologies: The European architecture after the 2026 reform package and what it means for national administrations,'' preprint, Figshare, Sep. 2026, doi: 10.6084/m9.figshare.33458914.
\bibitem{oug155} Government Emergency Ordinance No. 155/2024 of 30 Dec. 2024 on establishing a framework for the cybersecurity of networks and information systems in the national civil cyberspace, Monitorul Oficial no. 1332, 31 Dec. 2024.
\bibitem{law124} Law No. 124/2025 of 7 Jul. 2025 approving Government Emergency Ordinance No. 155/2024, Romania.
\bibitem{eckhardt} P. Eckhardt and A. Kotovskaia, ``The EU's cybersecurity framework: The interplay between the Cyber Resilience Act and the NIS 2 Directive,'' \emph{Int. Cybersecurity Law Review}, vol. 4, no. 2, pp. 147--164, 2023, doi: 10.1365/s43439-023-00084-z.
\bibitem{fuchs} D. Fuchs, ``Towards automatic compliance verification of the Cyber Resilience Act,'' M.Sc. thesis, Chair of IT Security, Technical University of Munich, in cooperation with Fraunhofer AISEC, Garching, Germany, 2024.
\bibitem{sacre} A. Sacr\'e, D. Tith, B. Hosselet, and J.-N. Colin, ``Automated regulatory compliance assessment for open-source software: A machine-readable policy approach applied to the Cyber Resilience Act,'' \emph{Applied Sciences}, vol. 16, no. 21, p. 10931, 2026, doi: 10.3390/app162110931.
\bibitem{stdreq} European Commission, Commission Implementing Decision C(2025) 618 of 3 February 2025 on a standardisation request to CEN, CENELEC and ETSI in support of Regulation (EU) 2024/2847, accepted by the three organisations on 3 April 2025; amended by C(2026) 7861 of 10 November 2026.
\bibitem{cyberbridge} N. Kekatos, G. Koutidis, C. Bratsas, S. Bucur, A.-M. Chirlejan, M. Curc\u{a}, A. Fountoulakis, M. Ioannou, P. Lacatus, A. Lekidis, E. Charalambous, A. Michael, T. Nianios, S. Purcaru, and A. Voulgaridis, ``The CYBER-BRIDGE project: An AI-powered platform for cross-border cybersecurity, compliance and forensics in the EU,'' in \emph{Proc. 2026 IEEE Int. Conf. Cyber Security and Resilience (CSR)}, Aug. 2026, pp. 565--570, doi: 10.1109/CSR69374.2026.11759616.
\bibitem{oscal} M. Iorga and M. Nguyen, ``Charting the course for NIST OSCAL,'' NIST CSWP 53 (initial public draft), 2 Dec. 2025, doi: 10.6028/NIST.CSWP.53.ipd.
\bibitem{iso27001} ISO/IEC 27001:2022, \emph{Information security, cybersecurity and privacy protection: Information security management systems: Requirements}, ISO/IEC, 2022.
\bibitem{opadocs} Open Policy Agent Documentation, Cloud Native Computing Foundation. [Online]. Available: https://www.openpolicyagent.org
\bibitem{chalubinska} K. Cha\l{}ubi\'nska-Jentkiewicz and M. Nowikowska, ``Entities involved in the policy of ensuring the security of network and information systems in the light of the NIS 2 Directive (Part 1),'' \emph{Cybersecurity and Law}, vol. 11, no. 1, pp. 5--20, 2024, doi: 10.35467/cal/187253.
\bibitem{enisa} European Union Agency for Cybersecurity (ENISA), ``NIS2 Directive: Sectors in scope,'' ENISA awareness infographic, 2024. [Online]. Available: https://www.enisa.europa.eu
\bibitem{implreg} Commission Implementing Regulation (EU) 2025/2392 of 28 November 2025 laying down the technical description of the categories of important and critical products with digital elements pursuant to Regulation (EU) 2024/2847, OJ L, 2025/2392, 1 Dec. 2025.
\bibitem{ruohonen} J. Ruohonen and P. Timmers, ``Vulnerability coordination under the Cyber Resilience Act,'' \emph{Applied Cybersecurity \& Internet Governance}, Nov. 2025, doi: 10.60097/acig/213350.
\bibitem{fedrampRFC} Federal Risk and Authorization Management Program (FedRAMP), ``RFC-0024: FedRAMP Rev5 machine-readable packages,'' U.S. General Services Administration, 2026. [Online]. Available: https://www.fedramp.gov/rfcs/0024
\bibitem{fedrampNTC} Federal Risk and Authorization Management Program (FedRAMP), ``Notice NTC-0013: Initial outcome of Rev5 baseline RFCs (RFC-0026 through RFC-0030),'' U.S. General Services Administration, 16 Jun. 2026. [Online]. Available: https://www.fedramp.gov/notices/0013/
\bibitem{ecso} European Cyber Security Organisation (ECSO), ``Actions beyond words: Automating audits for streamlined cybersecurity compliance in Europe,'' webinar, 23 Apr. 2025.
\bibitem{cncf} Cloud Native Computing Foundation, ``Cloud Native Computing Foundation announces Open Policy Agent graduation,'' CNCF press release, 4 Feb. 2021.
\bibitem{opirskyy} I. Opirskyy, O. Vakhula, P. Vorobets, and V. Fedorchenko, ``Agent-driven security as code for NIS2 compliance in regulated cloud environments,'' in \emph{Proc. CSDP 2026}, CEUR Workshop Proc., vol. 4223, pp. 172--188, 2026.
\bibitem{sailer} A. Sailer, Y. Watanabe, T. Yanagawa, H. Kitahara, and S. Takano, ``OSCAL-based AI-augmented CISO agent,'' presented at the OSCAL Monthly Workshop \#33, NIST, 19 Mar. 2025. Compliance-to-Policy: https://github.com/oscal-compass/compliance-to-policy
\bibitem{iyenghar} P. Iyenghar, ``Process-centric vulnerability handling evidence engineering for Cyber Resilience Act (CRA) compliance,'' in \emph{Proc. 21st Int. Conf. Evaluation of Novel Approaches to Software Engineering (ENASE)}, 2026, pp. 64--75, doi: 10.5220/0014747300004015.
\bibitem{cyberfort} N. Kekatos, G. Koutidis, M. Curc\u{a}, A. Fountoulakis, M. Ioannou, M. Ioannou, E. Iosif, P. Lacatus, A. Lekidis, A. Michael, and T. Nianios, ``CYBERFORT: A compliance-chain platform operationalising the Cyber Resilience Act for SMEs,'' in \emph{Proc. 2026 IEEE Int. Conf. Cyber Security and Resilience (CSR)}, Aug. 2026, pp. 655--660, doi: 10.1109/CSR69374.2026.11759936.
\bibitem{crasiem} G. Koutidis, N. Kekatos, M. Korgiala-Karyda, A. Lekidis, and T. Nianios, ``Preparing an AI-augmented SIEM for the EU Cyber Resilience Act: A practitioner case study,'' in \emph{Proc. 2026 IEEE Int. Conf. Cyber Security and Resilience (CSR)}, Aug. 2026, pp. 738--743, doi: 10.1109/CSR69374.2026.11759759.
\bibitem{amplifier} N. Kekatos, M. Ioannou, M. Korgiala-Karyda, A. Lekidis, and T. Nianios, ``The amplifier effect: Human-factor risks of AI-suggested correlation and auto-propagation in multi-framework GRC self-assessment,'' in \emph{Proc. 2026 IEEE Int. Conf. Cyber Security and Resilience (CSR)}, Aug. 2026, pp. 859--864, doi: 10.1109/CSR69374.2026.11759994.
\bibitem{nemo} G. Koutidis, N. Kekatos, T. Nianios, and A. Lekidis, ``Constrained-action AI remediation for SIEM/XDR via a NeMo-Guardrails proxy,'' in \emph{Proc. 2026 IEEE Int. Conf. Cyber Security and Resilience (CSR)}, Aug. 2026, pp. 871--876, doi: 10.1109/CSR69374.2026.11759868.
\bibitem{ir2690} Commission Implementing Regulation (EU) 2024/2690 of 17 October 2024 laying down rules for the application of Directive (EU) 2022/2555 as regards technical and methodological requirements of cybersecurity risk-management measures and further specification of the cases in which an incident is considered to be significant, OJ L, 2024/2690, 18 Oct. 2024.
\bibitem{enisaguide} European Union Agency for Cybersecurity (ENISA), ``NIS2 technical implementation guidance,'' 26 Jun. 2025. [Online]. Available: https://www.enisa.europa.eu/publications/NIS2-technical-implementation-guidance
\bibitem{oug104} Government Emergency Ordinance No. 104/2021 of 22 Sep. 2021 on the establishment of the National Cybersecurity Directorate, Monitorul Oficial no. 918, 24 Sep. 2021, approved by Law No. 11/2022, Romania.
\bibitem{d21} CYBER-BRIDGE Consortium, ``D2.1: Detailed scenarios and use-case report,'' Grant Agreement No. 101249702, Digital Europe Programme, 2026 (project deliverable).
\bibitem{aisoc} A. Gazani, S. Kounoupidis, P. Katsaros, N. Kekatos, G. Tsoumakas, and G. Koutidis, ``Architecting the secure AI-SOC: A neurosymbolic framework for pipeline integrity and threat mitigation,'' arXiv:2609.10707, 2026.
\bibitem{rvfabric} N. Kekatos, M. Chintri, P. Katsaros, A. Lekidis, T. Nianios, I. Seitoglou, A. Temperekidis, and S. Basagiannis, ``A resilient runtime-verification fabric for security monitoring of critical edge-IoT infrastructure,'' arXiv:2610.07282, 2026.
\bibitem{sandbox} N. Kekatos, M. Curc\u{a}, G. Koutidis, M. Nena, T. Nianios, R.-\c{S}. \c{S}andru, M. Ioannou, and C. Bratsas, ``From sandbox to enforcement: Confidence-qualified threat intelligence for critical infrastructure,'' arXiv:2610.07310, 2026.
\bibitem{gdpr} Regulation (EU) 2016/679 of the European Parliament and of the Council of 27 April 2016 (General Data Protection Regulation), OJ L 119, 4 May 2016.
\end{thebibliography}
\end{document}